\documentclass[letterpaper,journal]{IEEEtran}

\usepackage{amsmath,amsfonts}
\usepackage{algorithm}
\usepackage{algorithmic}
\usepackage{array}
\usepackage{graphicx}
\usepackage{xcolor}
\usepackage{cite}
\usepackage{url}

\begin{document}

\title{Semantic-Channel Decoding Interaction with
  Adaptive Multimodal Fusion for Task-Oriented Token Communications}

\author{%
  Haoqin Zhao, \IEEEmembership{Graduate Student Member}, \IEEEmembership{IEEE},
  Jiangbo Si, \IEEEmembership{Senior Member}, \IEEEmembership{IEEE},
  Zan Li, \IEEEmembership{Fellow}, \IEEEmembership{IEEE},
  Zhengyang Xu,
  Jun Zheng,
  and Tony Q.S. Quek, \IEEEmembership{Fellow}, \IEEEmembership{IEEE}
  \thanks{This work was supported in part by the National Natural Science Foundation of China
    under Grant U25A20396 and 62425103.}%
  \thanks{Haoqin Zhao, Jiangbo Si, Zan Li and Zhengyang Xu are with the State Key Laboratory
    of Integrated Services Networks, School of Telecommunication Engineering, Xidian
    University, Xi'an 710071, China (e-mail: hqzhao@stu.xidian.edu.cn; jbsi@xidian.edu.cn;
    zanli@xidian.edu.cn; 26011211227@stu.xidian.edu.cn).

    Jun Zheng is with the Beijing Space Information Transmission Center, Beijing 100094,
    China (zheng\_raindrop@163.com)

    Tony Q.S. Quek is with the Singapore University of Technology and Design, Singapore 487372
    (e-mail: tonyquek@sutd.edu.sg).
  }%
}


\maketitle

\begin{abstract}
  With advances in large AI models, token communication (TokCom) has become a promising paradigm
  for task-oriented wireless transmission.
  Existing TokCom receivers typically follow a unidirectional pipeline from channel decoding
  to semantic completion, leaving potentially erroneous semantic predictions unchecked.
  Therefore, we propose a novel semantic–channel decoding interaction (SCDI) receiver
  for interference recognition.
  Through bidirectional information exchange, SCDI jointly exploits semantic correlations
  and channel coding constraints to enhance error correction.
  In each iteration, SCDI uses an adaptive threshold to select reliable tokens as visual
  context for masked token prediction and selectively fuses the visual predictions with
  position-specific text priors based on their relative confidence.
  The low-density parity-check (LDPC) decoder uses bit-level semantic feedback and parity checks
  to refine bit decisions and update the context for the next iteration.
  Experimental results show that across additive white Gaussian noise (AWGN), Rician fading, and
  Rayleigh fading channels, SCDI achieves a signal-to-noise ratio (SNR) gain of at least 1.2~dB
  over conventional LDPC decoding and one-way semantic completion at zero observed token errors.
  The proposed scheme also enables more reliable downstream interference recognition while
  transmitting 98.65\% fewer bits per image than the lossless PNG baseline.
\end{abstract}


\section{Introduction}

\IEEEPARstart{T}{he} International Telecommunication Union (ITU) identifies massive
communication and ubiquitous connectivity as typical usage scenarios in the IMT-2030 framework
for sixth-generation (6G) mobile communications \cite{1_1}.
As the number of connected devices and the volume of service data continue to grow, the tension
between limited spectrum resources and wireless transmission demands has become increasingly
acute \cite{1_2, 1_3, 1_3_1}.
At the inception of information theory, Weaver examines communication across the technical,
semantic, and effectiveness levels, focusing respectively on the accurate transmission
of symbols, the precise conveyance of intended meaning, and its desired impact on
receiver behavior \cite{1_4}.
Conventional wireless systems operate at the technical level, pursuing error-free bit recovery
that is increasingly unsustainable under massive data transmission.
Meanwhile, in task-oriented services, not all information contributes equally to task outcomes.
Consequently, future network design should also consider the meaning and utility of information.
Accordingly, communication performance evaluation needs to account for downstream
task completion \cite{1_5}.

Guided by this principle, existing studies have applied semantic communication to text, speech,
and image transmission, extracting task-relevant semantic features at the transmitter to reduce
transmitted data volume while effectively accomplishing downstream tasks.
\cite{1_6} designs task-oriented semantic transmission models for scenarios such as image
retrieval, machine translation, and visual question answering.
\cite{1_7} extracts semantic features related to speech content to support speech recognition
and synthesis at the receiver.
\cite{1_8} further incorporates task inference accuracy and spectral efficiency into codebook
design for digital semantic communication, balancing task requirements with channel utilization.
However, most existing methods tailor end-to-end models to specific tasks, tightly coupling
semantic representations with predefined objectives and limiting cross-task generalization.


In recent years, artificial intelligence (AI) has rapidly entered the era of large AI models
(LAMs), encompassing representative paradigms such as large language models (LLMs) and large
vision models (LVMs) \cite{1_9, 1_10, 1_11}.
Pretrained on massive datasets, LAMs have demonstrated remarkable capabilities
in semantic understanding, contextual reasoning, and cross-task transfer, impacting
numerous technical domains.
Driven by LAMs, a new semantic communication paradigm, known as token communication (TokCom),
has emerged \cite{1_12}.
At its core, it employs pretrained models to map source information from different modalities
into model-compatible token sequences, organizing selection, compression, transmission,
and recovery at the token level to support content reconstruction and downstream task
processing at the receiver.
Compared with conventional semantic communication, TokCom not only provides a standardized,
unified semantic representation that efficiently adapts to existing digital communication links,
but also exhibits generalization capability, making it a promising evolutionary direction
for future wireless communications \cite{1_13, 1_14, 1_14_1}.

In TokCom, reliable token recovery is a core challenge at the receiver, directly determining
source reconstruction accuracy and downstream task performance.
During wireless transmission, channel noise and interference may induce token index recovery
errors; once treated as known context, erroneous tokens can further disrupt semantic inference
at other positions and mislead the generative outputs of LAMs.
Existing studies on tasks such as image classification have demonstrated that, rather than
allowing corrupted tokens to contaminate subsequent recovery, it is preferable to directly
mask low-reliability tokens and leverage the contextual inference capability of pretrained LAMs
to predict and complete them \cite{1_15}.
Accordingly, token recovery at the receiver typically comprises two coupled stages: first,
assessing token reliability at each position to screen and mask unreliable ones; second,
completing the masked tokens based on the retained high-reliability context to reconstruct
the source information and support downstream task processing.

Building on this paradigm, existing studies have adapted token recovery to the transmission
requirements of different modalities.
In image transmission, \cite{1_16} performs packet-level error detection via cyclic redundancy
check (CRC), uniformly masks all tokens within corrupted packets, and infers the missing content
using the Masked Generative Image Transformer (MaskGIT).
Likewise, \cite{1_17} proposes ResiComp, a loss-resilient neural image compression framework
that leverages a dual-functional bidirectional masked Transformer to complete latent visual
tokens lost due to packet drops.
In audio transmission, SoundSpring \cite{1_18} employs a bidirectional
masked language model (MLM) to restore audio tokens masked by packet erasures
using neighboring context.
In video transmission, \cite{1_19} presents Reparo, which utilizes spatio-temporal context from
both the current and preceding frames through a spatio-temporal Vision Transformer (ViT)-based
generative model to complete missing visual tokens and reconstruct video frames.
Furthermore, cross-modal information fusion can enhance token recovery \cite{1_20, 1_21}.
Specifically, \cite{1_22} incorporates textual descriptions of the image into a text-guided
masked generative model (MaskGen), enabling the receiver to jointly exploit visual context
and cross-modal semantic information to predict corrupted image tokens.
However, when multiple tokens are encapsulated within a single packet, such packet-level uniform
masking can discard correctly decoded tokens in the same erroneous packet, thereby diminishing
the reliable contextual information available at the receiver.

To address this limitation, existing studies further introduce cross-layer semantic error
correction (CL-SEC) mechanisms that integrate physical-layer demodulation or channel-decoding
soft information with the contextual semantic probabilities of LAMs to enable finer-grained
token-level selection and recovery.
Specifically, \cite{1_23} masks low-confidence words based on bit-level log-likelihood ratios
(LLRs) from soft-output channel decoding and applies Bayesian fusion to combine physical-layer
channel distributions with MLM probabilities for verbatim recovery, while \cite{1_24} further
validates its real-time feasibility on a software-defined radio (SDR) testbed.
Meanwhile, \cite{1_25} masks unreliable tokens using demodulation-derived LLRs and performs
dual-stage channel-posterior integration at both the input and output of the MLM
for joint token reconstruction.
Extending this paradigm to the visual modality, \cite{1_26} introduces Image CL-SEC, which
combines physical-layer channel soft information with visual contextual probabilities to perform
fine-grained error correction on corrupted image tokens.
Similarly, \cite{1_27} proposes AdapToC, which fuses LLR and CRC cues with MaskGIT probabilities
to adaptively refine uncertain tokens, improving image reconstruction quality.

However, the aforementioned methods all follow a unidirectional processing paradigm from channel
decoding to semantic recovery and still face four limitations: 1) channel decoding relies
solely on parity-check constraints, failing to exploit the intrinsic semantic correlations
within the transmitted information to assist error correction; 2) token screening is highly
sensitive to the reliability threshold, as a high threshold may leave insufficient context,
especially under poor channel conditions, while a low threshold risks retaining erroneous
tokens; 3) generative hallucinations in LAMs may lead to incorrect codebook indices that
unidirectional receivers struggle to detect and correct, potentially degrading reconstruction
quality; and 4) some existing multimodal approaches apply text guidance indiscriminately,
overlooking that not all textual information is beneficial to every masked token and potentially
introducing semantic noise.
Motivated by these challenges, we consider interference recognition from time-frequency images
as the downstream task in TokCom and propose a semantic-channel decoding interaction (SCDI)
receiver framework with adaptive multimodal fusion.
This framework establishes a bidirectional iterative interaction mechanism between the semantic
information generated by LAMs and the soft information from channel decoding, achieving
accurate recovery of unreliable tokens and thereby efficiently accomplishing the downstream task
with low communication overhead.
The main contributions of this paper are summarized as follows:

\begin{figure*}[t]
  \setlength{\belowcaptionskip}{-0.5cm}
  \centering
  \includegraphics[width=7in]{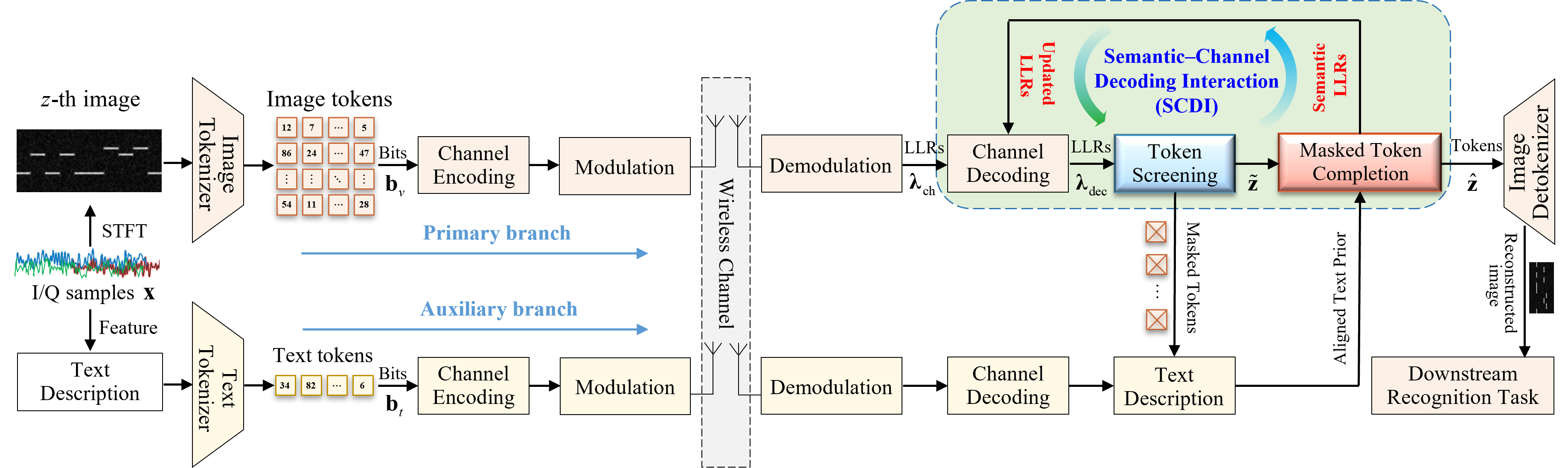}
  \caption{Multimodal token communication system for interference recognition. Left: front-end
    node (transmitter); right: control center (receiver).}
  \label{model}
\end{figure*}

\begin{itemize}
  \item We design a closed-loop feedback mechanism that converts the predicted distributions
    of masked tokens into bit-level semantic LLRs, which are clipped, damped, and added to the
    original channel LLRs as decoder input.
    The decoder then exploits parity-check constraints to refine bit decisions and uses
    the updated reliable tokens to guide the next round of semantic prediction, reducing
    hallucination-induced token errors.

  \item We develop a dynamic token screening method.
    After each decoding round, tokens with stable bit decisions satisfying local parity-check
    constraints are selected into a candidate set, and an adaptive screening threshold
    is determined from the decoder posteriors to bound the cumulative estimated error risk of
    retained tokens within a preset budget, providing reliable context for semantic inference.

  \item We propose an adaptive vision-text fusion method that determines whether and to what
    extent textual information should guide the prediction of each masked token.
    Specifically, time-frequency alignment yields position-specific text priors,
    and peak-ratio gated fusion (PRGF) incorporates and adaptively weights each prior only
    when its peak probability exceeds that of the visual prediction, avoiding semantic
    noise from indiscriminate fusion.
\end{itemize}

The remainder of this paper is organized as follows.
Section II introduces the TokCom system model and end-to-end transmission workflow.
The proposed SCDI receiver scheme is detailed in Section III.
Section IV presents performance comparisons, ablation studies, and an analysis
of communication overhead.
Finally, Section V concludes this paper.

\section{System Model}

We consider a spectrum monitoring scenario in which a front-end node acquires wireless
signals and transmits observed data to a control center for centralized analysis
and interference recognition.
Reporting only hard classification labels from local recognition risks misclassification
and leaves the control center without the observations needed for independent
inspection and verification.
Thus, the front-end node needs to transmit time-frequency images along with the
corresponding signal features.
However, directly transmitting raw data incurs excessive communication overhead.
To address this, we adopt the multimodal TokCom system shown in Fig. \ref{model}, consisting
of the front-end node (transmitter), a wireless channel, and the control center (receiver).
The transmitter maps the time-frequency image and feature description into tokens for encoding
and transmission, while the receiver reliably recovers the tokens and reconstructs the
time-frequency image to perform downstream interference recognition.
Each stage of this end-to-end process is described below.

\subsection{Source Information Representation}

After quadrature downconversion and sampling at the transmitter,
the acquired wireless signal is represented by a complex baseband
in-phase and quadrature (I/Q) sequence of length $\Lambda_{\mathrm s}$,
$\mathbf x=[x[0],x[1],\ldots,x[\Lambda_{\mathrm s}-1]]^{\mathsf T}\in\mathbb C^{\Lambda_{\mathrm s}}$,
where $x[\nu]=x_{\mathrm I}[\nu]+\mathrm j x_{\mathrm Q}[\nu]$ for
$\nu=0,\ldots,\Lambda_{\mathrm s}-1$.
Here, $x_{\mathrm I}[\nu]$ and $x_{\mathrm Q}[\nu]$ denote the in-phase and quadrature
components of the $\nu$-th sample, respectively, and $\mathrm j$ is the imaginary unit.

To characterize the spectral content of the observed signal and its variation over time,
the transmitter applies the short-time Fourier transform (STFT) and converts the resulting
representation into a time-frequency image \cite{2_1}.
It also extracts signal features from the same I/Q sequence and organizes them into a textual
description to assist image recovery and interference recognition at the receiver.
Therefore, the time-frequency image and feature description form the source inputs to the image
and text branches, respectively.

\subsection{Token Transmission}

The representation and generalization capabilities of pretrained LAMs allow source information
to be converted into token sequences for transmission.
Tokens are broadly classified as discrete or continuous according to their
representation \cite{2_2, 2_3}.
Discrete tokens correspond to symbol indices in a finite vocabulary or codebook, whereas
continuous tokens are represented by continuous feature vectors.
Discrete tokens can be mapped to bit sequences, making them easier to integrate into existing
digital communication links.
Thus, we convert the time-frequency images and textual descriptions of signal features into
separate discrete token sequences.
The conversion procedures are described below.

1) Images to tokens: For the image branch, let $Z$ denote the total number
of time-frequency images.
We consider the $z$-th image for a fixed $z\in\{1,\ldots,Z\}$.
This image is represented by $L$ tokens, with $z_\ell$ denoting the token ID at position
$\ell\in\{1,\ldots,L\}$.
The transmitter applies a visual encoder to this image and arranges the resulting latent feature
vectors in a predefined spatial order to form
\begin{equation}
  \label{embed}
  \mathbf U = [\mathbf u_1,\mathbf u_2,\ldots,\mathbf u_L] \in\mathbb R^{d\times L},
\end{equation}
where $\mathbf u_\ell\in\mathbb R^d$ is the latent feature vector at position $\ell$ of the
$z$-th image and $d$ is the feature dimension.
Quantizing $\mathbf u_\ell$ yields the token ID $z_\ell$.
Each vector represents a local image region and may include neighboring context.

The continuous features are then quantized using a previously learned codebook
$\mathcal C=\{\mathbf e_0,\mathbf e_1,\ldots,\mathbf e_{K-1}\}$, where $K$ is the codebook size
and $\mathbf e_k\in\mathbb R^d$ is the $k$-th codebook vector.
For each feature $\mathbf u_\ell$, the nearest codebook vector is selected by minimizing the
squared Euclidean distance, and its index is assigned as the corresponding discrete token ID:
\begin{equation}
  \label{zi}
  z_\ell = \underset{k\in\mathcal V}{\arg\min}
    \left\|\mathbf u_\ell-\mathbf e_k\right\|_2^2,
    \qquad \ell=1,\ldots,L,
\end{equation}
where $\mathcal V=\{0,1,\ldots,K-1\}$ is the codebook index set.
The continuous feature $\mathbf u_\ell$ is thus represented by the discrete index $z_\ell$,
with $\mathbf e_{z_\ell}$ as its quantized representation.
Arranging these indices in the original spatial order gives the image token sequence
\begin{equation}
  \label{z}
  \mathbf z = [z_1,z_2,\ldots,z_L]^{\mathsf T} \in\mathcal V^L.
\end{equation}
Each token ID identifies the selected codebook vector, while its position in the sequence
preserves the corresponding spatial relationship.

For digital transmission, the transmitter uses a fixed one-to-one binary mapping $\beta$
to represent each token ID with $B=\lceil\log_2K\rceil$ bits.
The bit vector corresponding to token $z_\ell$ is
\begin{equation}
  \label{bl}
  \mathbf b_\ell = \beta(z_\ell)
    = [b_{\ell,1},b_{\ell,2},\ldots,b_{\ell,B}]^{\mathsf T} \in\{0,1\}^{B}.
\end{equation}

Concatenating these vectors gives the image source bitstream
\begin{equation}
  \label{bv}
  \mathbf b_{\mathrm v} = [\mathbf b_1^{\mathsf T},\mathbf b_2^{\mathsf T},
    \ldots,\mathbf b_L^{\mathsf T}]^{\mathsf T} \in\{0,1\}^{LB}.
\end{equation}

The total payload is therefore $LB=L\lceil\log_2K\rceil$ source bits per image.

2) Text to tokens: The text tokenizer segments the signal feature description into tokens
and assigns each an integer ID through vocabulary lookup.
These IDs are converted into fixed-length binary representations, with the bit length determined
by the text vocabulary size.
The resulting bit sequences are concatenated in their original order to form the text source
bitstream $\mathbf b_{\mathrm t}$.

Then, the transmitter applies channel coding and modulation separately to the source bitstreams
from the image and text branches to generate the corresponding transmit symbol sequences.

\subsection{Wireless Channel Model}

The resulting transmit symbol sequences are then sent over a wireless channel.
To evaluate system robustness under diverse propagation environments, we adopt a general fading
channel model, where the $q$-th received symbol for either branch is expressed as
\begin{equation}
  \label{gain}
  y_q = h_q s_q + n_q,
\end{equation}
where $s_q$ denotes the transmitted symbol, $h_q$ is the complex channel coefficient,
and $n_q \sim \mathcal{CN}(0, \sigma_n^2)$ is i.i.d. circularly symmetric complex Gaussian noise
with variance $\sigma_n^2 = \mathbb{E}[|n_q|^2]$, independent of $s_q$ and $h_q$.

Specifically, we consider three representative channel models normalized to unit
average channel power, i.e., $\mathbb{E}[|h_q|^2] = 1$ \cite{2_4, 2_5}: 1) an additive
white Gaussian noise (AWGN) channel with $h_q = 1$; 2) a Rician fading channel with
$h_q = \sqrt{\frac{K_{\mathrm{R}}}{K_{\mathrm{R}}+1}} + \sqrt{\frac{1}{K_{\mathrm{R}}+1}}\,g_q$,
where $K_{\mathrm{R}}$ is the Rician factor and $g_q \sim \mathcal{CN}(0, 1)$ represents
the i.i.d. scattered component; and 3) a Rayleigh fading channel (corresponding to
$K_{\mathrm{R}} = 0$) where $h_q \sim \mathcal{CN}(0, 1)$ is drawn independently across symbols.
Accordingly, the average received signal-to-noise ratio (SNR) is defined as
\begin{equation}
  \label{snr}
  \gamma = \frac{\mathbb{E}[|h_q|^2] P_{\mathrm s}}{\sigma_n^2}
    = \frac{P_{\mathrm s}}{\sigma_n^2},
\end{equation}
where $P_{\mathrm s} = \mathbb{E}[|s_q|^2]$ is the average transmit symbol power.

\subsection{Token Recovery and Task Output}

At the receiver, the received symbols are first soft-demodulated to obtain bit-level information
for subsequent channel decoding and discrete token recovery.
The image branch carries the primary information, while the text branch provides
auxiliary semantic information.
Since the text description requires relatively few source bits, stronger error protection can be
applied to improve text recovery reliability with modest additional overhead.
Meanwhile, accurate image token recovery is central to receiver design, as it directly affects
time-frequency image reconstruction quality and downstream recognition performance.
We therefore propose a receiver framework that fuses visual context from LAMs with text-derived
physical priors for semantic inference.
The semantic inference module and the channel decoder iteratively exchange soft information
to improve the accuracy and reliability of image token recovery.
Finally, the recovered image tokens are passed through a visual decoder to reconstruct the image
for interference recognition.
This subsection outlines the overall receiver workflow, the key module designs and the iterative
interaction mechanism are detailed in the next section.

Specifically, for the image branch, the soft demodulator uses the received symbols, channel
coefficient, noise variance, and modulation mapping to evaluate the probabilities of each coded
bit being $0$ or $1$ under the channel model described above.
Soft information is represented by the logarithm of the ratio of these probabilities.
For the $a$-th coded bit $c_{q,a}$ mapped to the $q$-th transmit symbol,
the channel LLR is expressed as
\begin{equation}
  \label{cllr}
  \lambda_{q,a}^{\mathrm{ch}} =
    \ln\frac{\Pr(c_{q,a}=0\mid y_q,h_q)}{\Pr(c_{q,a}=1\mid y_q,h_q)}.
\end{equation}

Arranging these LLRs in the order of the coded bits yields the soft demodulator output
$\boldsymbol\lambda_{\mathrm{ch}}$, which is then passed to the channel decoder.
The decoder refines the bit estimates using the code constraints and outputs the LLRs
corresponding to the image source bits, denoted by $\boldsymbol\lambda_{\mathrm{dec}}$.

Following the bit mapping and ordering rules used at the transmitter, the receiver forms
token estimates from groups of $B$ information bits and evaluates their reliability
using the associated decoder LLRs.
Token estimates that fail the reliability screening criteria are replaced by the mask symbol
$[\mathrm{MASK}]$, while the remaining estimates are retained, producing a partially masked
token sequence $\tilde{\mathbf{z}}$.
The retained tokens provide visual context, and the masked positions identify the content
requiring further recovery.

The pretrained LVM uses the retained tokens in the partially masked sequence as context
to predict a probability distribution over visual codebook indices at each masked position.
The receiver extracts physical signal features from the recovered text and uses them to
construct a position-specific prior over the same indices.
It then selectively fuses each visual prediction with the corresponding text-derived prior
to obtain a semantic prediction distribution for each masked token.

The receiver derives bit-level semantic LLRs $\boldsymbol{\lambda}_{\mathrm{sem}}$ from the
semantic prediction distributions to update the semantic priors, which are then added to the
corresponding entries of the initial channel LLRs $\boldsymbol{\lambda}_{\mathrm{ch}}$ to form
the input for the next decoding round.
Using the resulting decoder output, the receiver reassesses token reliability and updates the
masked positions and visual context, forming a bidirectional iterative process between semantic
inference and channel decoding.

Once the stopping criterion is met, the receiver retains the reliable tokens from the final
decoding output and completes any remaining masked positions using the semantic completion model
to obtain the recovered image token sequence $\hat{\mathbf{z}}$.
The reconstruction of the $z$-th time-frequency image is given by
$\mathcal D_{\mathrm v}(\widehat{\mathbf z})$, where $\mathcal D_{\mathrm v}(\cdot)$ performs
codebook lookup, spatial reshaping, and visual decoding.

Finally, the receiver analyzes the time-frequency distribution and structural features
of the reconstructed image to identify the interference type in the observed signal, supporting
interference assessment at the control center.

\section{Proposed Semantic–Channel Decoding Interaction Scheme}

\begin{figure*}[t]
  \setlength{\belowcaptionskip}{-0.5cm}
  \centering
  \includegraphics[width=7.16in]{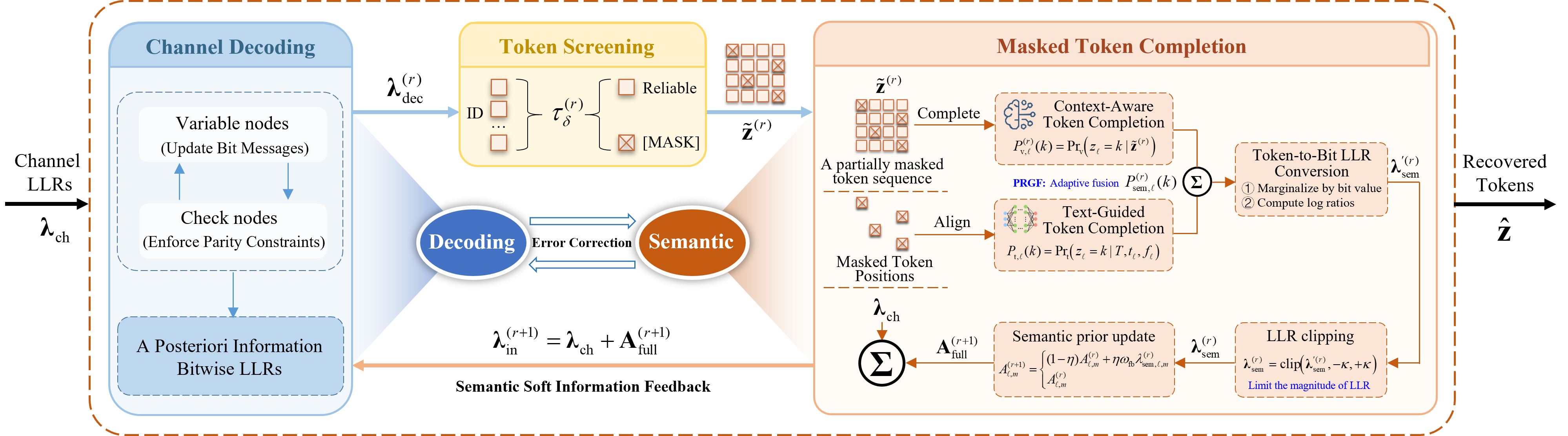}
  \caption{Reliable Token Recovery via Interactive Enhancement of Text-assisted Semantic
    Inference and Channel Decoding.}
  \label{method}
\end{figure*}

Existing TokCom receivers typically follow a unidirectional recovery pipeline in which a LAM
uses contextual information to recover masked tokens after channel decoding.
This pipeline is sensitive to the token reliability threshold.
An overly high threshold leaves too few tokens to provide sufficient context.
An overly low threshold may retain erroneous tokens in the context and impair
semantic completion.
More importantly, model hallucinations can cause the recovered tokens to differ from the
transmitted ones, and existing methods have limited means to correct such prediction errors.
To address these limitations, in this section, we propose the bidirectional iterative receiver
framework shown in Fig. \ref{method}, which couples semantic inference with channel decoding.
Semantic soft information provides additional evidence for decisions on low-reliability bits.
The low-density parity-check (LDPC) decoder then uses parity-check constraints to correct
potential bit decision errors arising from semantic predictions, and its updated output guides
the next round of semantic completion.
By enhancing the reliability of received soft information, this iterative exchange facilitates
efficient image token recovery, thereby providing more accurate inputs for time-frequency image
reconstruction and downstream interference recognition.
The following subsections detail the design of the key receiver modules and their interactions.

\subsection{Token Screening with an Adaptive Reliability Threshold}

To provide the semantic completion module with reliable visual context, the receiver
assesses the reliability of each image token using the bit-level posterior information from
each round of channel decoding.
It retains tokens that meet an adaptive reliability threshold and masks the remaining positions.
Let $r$ index the rounds of interaction between channel decoding and semantic completion,
with $r=0$ denoting the initial LDPC decoding pass based solely on soft channel information.
In subsequent rounds, the receiver incorporates semantic feedback into channel decoding
and uses the resulting decoder output to update both the visual context and the set
of positions requiring completion.

\begin{figure}[t]
  \centering
  \includegraphics[width=3.4in]{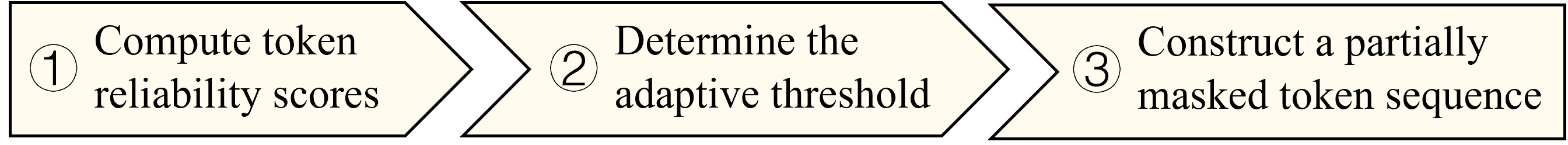}
  \caption{Token screening workflow.}
  \label{t}
\end{figure}

The workflow of this module is shown in Fig. \ref{t}.
The receiver first computes a reliability score for each token.
For the $z$-th image, let $\boldsymbol{\lambda}_{\mathrm{dec}}^{(r)}\in\mathbb R^{LB}$ collect
the posterior LLRs of its information bits after channel decoding in round $r$.
Its entries follow the ordering of the image source bitstream $\mathbf b_{\mathrm v}$
in \eqref{bv}.
Under the binary mapping in \eqref{bl}, the posterior LLR for the $m$-th bit
$b_{\ell,m}$ of token $z_\ell$ is
\begin{equation}
  \label{zllr}
  \lambda_{\mathrm{dec},\ell,m}^{(r)} =
    \bigl[\boldsymbol{\lambda}_{\mathrm{dec}}^{(r)}\bigr]_{(\ell-1)B+m},
\end{equation}
where $m\in\{1,\ldots,B\}$.
With the LLR sign convention in \eqref{cllr}, the hard decision on this bit and its
estimated error probability are

\begin{equation}
  \label{z1}
  \widehat b_{\ell,m}^{(r)} = \mathbf 1\!\left\{\lambda_{\mathrm{dec},\ell,m}^{(r)}<0\right\},
\end{equation}
\begin{equation}
  \label{z2}
  \varepsilon_{\ell,m}^{(r)} =
    \frac{1}{1+\exp\!\left(\left|\lambda_{\mathrm{dec},\ell,m}^{(r)}\right|\right)},
\end{equation}
where $\mathbf 1\{\cdot\}$ is the indicator function.
Here, the LLR sign determines the bit decision $\widehat b_{\ell,m}^{(r)}$, while
$\varepsilon_{\ell,m}^{(r)}$ quantifies its decision uncertainty, with a smaller value
indicating higher confidence.

The one-to-one mapping in \eqref{bl} implies that a token decision is correct if and only if all
$B$ bits of its label are correct.
The token error event is thus the union of the corresponding bit error events.
By the union bound, its probability is at most the sum of the individual bit error
probabilities, even when the bit errors are dependent.
We define the reliability score of token $z_\ell$ in round $r$ as
\begin{equation}
  \label{re}
  \rho_\ell^{(r)} = \max\!\left\{0,\;1-\sum_{m=1}^{B}\varepsilon_{\ell,m}^{(r)}\right\}.
\end{equation}

For exact bitwise posterior LLRs, $\rho_\ell^{(r)}$ is a lower bound on the posterior
probability of a correct decision for token $z_\ell$.
The LDPC decoder uses belief propagation (BP) to approximate these LLRs.
Then, we use $1-\rho_\ell^{(r)}$ as an estimate of the token error risk.

Second, after computing the token reliability scores, the receiver determines the adaptive
decision threshold for round $r$.
Since the receiver cannot directly verify whether the decoded bits match the transmitted bits,
it first identifies candidate token positions based on the stability of the bit decisions
and their consistency with local parity checks.
It then selects the threshold using the estimated error risks of the candidate tokens.

For each of the $B$ information bits of the token at position $\ell$, the receiver
compares the hard decision after the penultimate BP iteration with that after the final BP
iteration of the current round.
If any bit decision flips, the token decision has changed between iterations, and the receiver
marks position $\ell$ for masking.
The receiver then uses the final hard decisions on the codeword bits to evaluate every
parity-check equation involving at least one of these $B$ information bits.
A failed check indicates that at least one participating bit was decoded incorrectly.
Since the check alone cannot identify which bits are in error, the receiver also marks position
$\ell$ for masking in this case.
The receiver includes position $\ell$ in the candidate set $\mathcal A^{(r)}$ only if the hard
decisions on all $B$ information bits agree bit for bit across the final two BP iterations
and all associated parity checks are satisfied.

Then, the receiver uses the estimated error risks to determine which positions
in $\mathcal A^{(r)}$ to retain.
For each candidate position $\ell$, $1-\rho_\ell^{(r)}$ represents the estimated risk
of a token decision error.
To determine the reliability threshold for round $r$, the receiver gives priority to more
reliable candidates while ensuring that the sum of the estimated error risks over the retained
positions does not exceed the risk budget $\delta$.
Specifically, the receiver considers the candidates in descending order of $\rho_\ell^{(r)}$
and retains them in that order until adding the next candidate would cause the cumulative
estimated risk to exceed $\delta$.
Let $\mathcal S_\delta^{(r)}$ denote the resulting set of retained positions.
When at least one candidate is retained and at least one is excluded, the threshold for budget
$\delta$, denoted by $\tau_\delta^{(r)}$, is the midpoint between the reliability scores of the
last retained candidate and the first excluded candidate, given by
\begin{equation}
  \label{th}
  \tau_\delta^{(r)} = \frac{1}{2}\left(
    \min_{\ell\in\mathcal S_\delta^{(r)}} \rho_\ell^{(r)}
    + \max_{\ell\in\mathcal A^{(r)}\setminus\mathcal S_\delta^{(r)}} \rho_\ell^{(r)}
  \right).
\end{equation}

If no candidate is retained, the receiver sets $\tau_\delta^{(r)}=1$.
If $\mathcal A^{(r)}$ is nonempty and all candidates are retained, it sets
$\tau_\delta^{(r)}=0$.

Finally, the receiver constructs the partially masked token sequence
$\widetilde{\mathbf z}^{(r)}=[\widetilde z_1^{(r)},\ldots,\widetilde z_L^{(r)}]^{\mathrm T}$
in the same spatial order as the image token sequence in \eqref{z}.
Let $\widehat{\mathbf b}_\ell^{(r)}=[\widehat b_{\ell,1}^{(r)},\ldots,\widehat b_{\ell,B}^{(r)}]^{\mathrm T}$
collect the $B$ hard bit decisions at position $\ell$ obtained from \eqref{z1}.
For each position in $\mathcal S_\delta^{(r)}$ whose reliability score meets the threshold
$\tau_\delta^{(r)}$, the receiver recovers the token ID using the inverse of the
binary mapping in \eqref{bl}.
It assigns the mask symbol $[\mathrm{MASK}]$ to all remaining positions.
The resulting sequence entries are
\begin{equation}
  \label{th1}
  \widetilde z_\ell^{(r)} =
  \begin{cases}
    \beta^{-1}\!\left(\widehat{\mathbf b}_\ell^{(r)}\right),
      & \ell\in\mathcal S_\delta^{(r)}
        \ \text{and}\ \rho_\ell^{(r)}\geq\tau_\delta^{(r)},\\[3pt]
    [\mathrm{MASK}],
      & \text{otherwise}.
  \end{cases}
\end{equation}

In summary, after each LDPC decoding round, the receiver uses the updated bitwise posterior LLRs
to reassess the reliability of each token and adjusts the decision threshold accordingly to form
the partially masked token sequence $\widetilde{\mathbf z}^{(r)}$.
This adaptive update allows the receiver to use previously masked tokens as visual context once
they meet the retention criteria and to mask previously retained tokens if their reliability
falls below the current threshold.

\subsection{Masked Token Prediction and Text Prior Generation}

In round $r$, the receiver screens the image tokens to form the partially masked sequence
$\widetilde{\mathbf{z}}^{(r)}$, where each masked position corresponds to a token that the
decoder cannot yet resolve reliably.
To guide the next decoding round, the receiver generates two unimodal predictive
distributions over the visual codebook at each masked position: a visual distribution inferred
from the retained context and a position-specific text prior aligned to the corresponding
time--frequency region.

(1) Masked Token Prediction from Visual Context: Visual generative models that operate on
discrete tokens can learn spatial dependencies among image regions and use the visible content
to infer missing image tokens.
We use a pretrained Masked Generative Image Transformer (MaskGIT), which aggregates visual
context across positions through bidirectional self-attention \cite{2_6}.
In a single forward pass, MaskGIT scores candidate tokens at all masked positions in parallel.

In round $r$, the receiver feeds the masked sequence $\widetilde{\mathbf z}^{(r)}$ into MaskGIT,
with the retained reliable tokens providing the visual context.
Let $\mathcal M^{(r)}$ denote the set of masked positions in this round.
For each $\ell\in\mathcal M^{(r)}$, MaskGIT assigns a score to each candidate
index in the visual codebook.
The receiver applies softmax to these scores to obtain the predicted probability that the
original token $z_\ell$ has codebook index $k$,
\begin{equation}
  \label{pv}
  P_{\mathrm v,\ell}^{(r)}(k) =
    \Pr\nolimits_{\mathrm v}\!\left(z_\ell=k\mid\widetilde{\mathbf z}^{(r)}\right),
    \qquad k\in\mathcal V.
\end{equation}
where $\Pr_{\mathrm v}(\cdot\mid\cdot)$ denotes the conditional probability
estimated by MaskGIT.
The visual codebook used in this work contains $K=1024$ entries.
At each masked position $\ell$, the resulting probabilities form a 1024-dimensional predictive
distribution satisfying $\sum_{k\in\mathcal V}P_{\mathrm v,\ell}^{(r)}(k)=1$.

(2) Text Prior Generation via Time--Frequency Alignment:
From the same I/Q sequence $\mathbf{x}$ used to generate the image, the transmitter extracts
a compact, general-purpose time--frequency summary, capturing both coarse grid-level energy
statistics and temporal ridge trajectories.
A LAM converts these measurements into a concise textual description, while the structured
summary is retained in a fixed format to preserve numerical precision.
Because the text branch requires relatively few source bits, stronger channel protection can be
applied to improve its reception reliability.

Once the receiver recovers the text description $T$, it aligns the global time--frequency
summary with each masked token $\ell \in \mathcal{M}^{(r)}$ using the token's two-dimensional
grid coordinates $(t_\ell, f_\ell)$, where the column and row indices identify the corresponding
time and frequency intervals, respectively.
By combining the positional coordinates $(t_\ell, f_\ell)$ with local and global
descriptors extracted from $T$, the receiver constructs a position-specific aligned
feature vector $\boldsymbol{\phi}_\ell(T)$ that distinguishes background regions,
band interiors, and spectral edges.

\begin{figure}[t]
  \centering
  \includegraphics[width=3.5in]{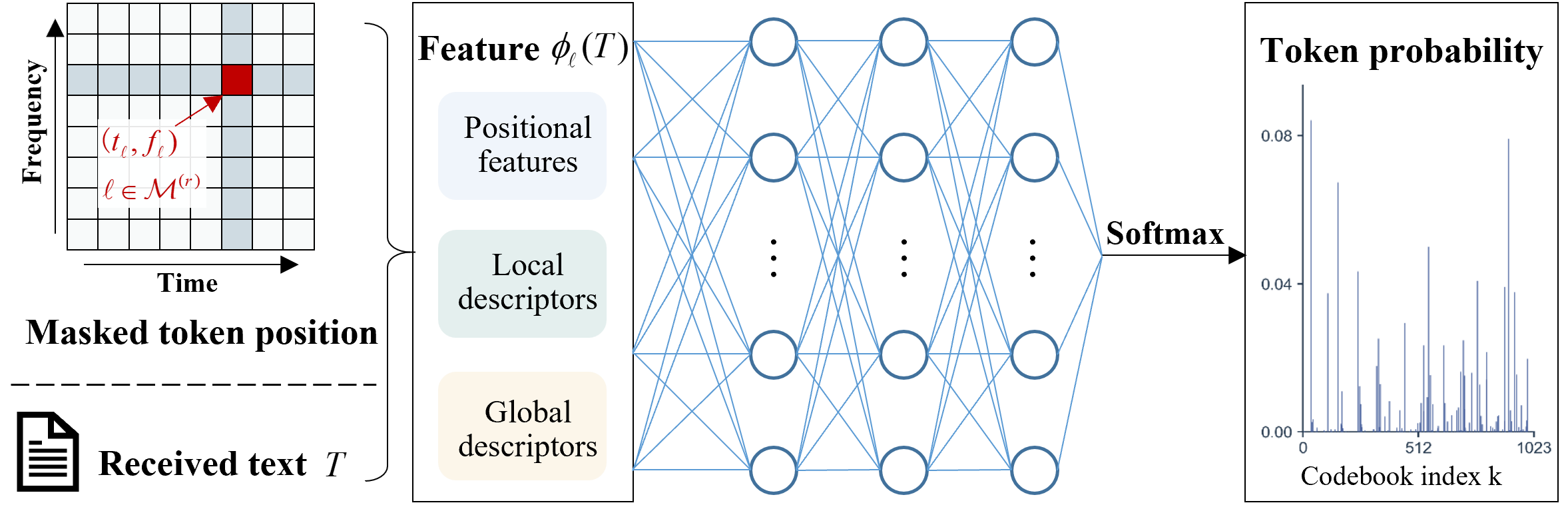}
  \caption{Text prior generation via time–frequency alignment.}
  \label{text}
\end{figure}

As illustrated in Fig. \ref{text}, a lightweight multilayer perceptron
(MLP) maps $\boldsymbol{\phi}_\ell(T)$ to a probability distribution
$p_\theta(k \mid \boldsymbol{\phi}_\ell(T))$ over the visual codebook indices
$k \in \mathcal{V}$, where $\theta$ denotes the trainable parameters.
During offline training on $N_{\mathrm{tr}}$ image--text pairs
$\{(T_n, \mathbf{z}_n)\}_{n=1}^{N_{\mathrm{tr}}}$ derived from independent signal samples,
the MLP is optimized via cross-entropy minimization:
\begin{equation}
  \label{mlp-loss}
  \mathcal{L}_{\mathrm{t}}(\theta) = -\frac{1}{N_{\mathrm{tr}} L}
    \sum_{n=1}^{N_{\mathrm{tr}}}\sum_{\ell=1}^{L}
    \log p_\theta\bigl(z_{n,\ell} \mid \boldsymbol{\phi}_\ell(T_n)\bigr),
\end{equation}
where $z_{n,\ell}$ is the ground-truth codebook index at position $\ell$ of the $n$-th image.
During online inference, the trained MLP yields the text-derived prior
\begin{equation}
  \label{pt}
  P_{\mathrm{t},\ell}(k) =
    \Pr\nolimits_{\mathrm{t}}(z_\ell = k \mid T, t_\ell, f_\ell),
    \quad k \in \mathcal{V}.
\end{equation}
Since $T$ and the token grid coordinates $(t_\ell, f_\ell)$ remain invariant across
decoding rounds, the receiver computes $P_{\mathrm{t},\ell}$ once per image and reuses
it in all subsequent rounds.

\subsection{Adaptive Vision--Text Fusion via Peak-Ratio Gating}

While the text prior $P_{\mathrm{t},\ell}$ in \eqref{pt} remains fixed at a given position,
the visual prediction $P_{\mathrm{v},\ell}^{(r)}$ in \eqref{pv} evolves as the decoder updates
the reliable context across rounds.
For example, a reported ridge trajectory may help localize a band edge when few neighboring
tokens are reliable, whereas once adjacent tokens are recovered, the visual context alone may
already resolve that region accurately.
Conversely, applying text guidance indiscriminately to irrelevant regions can introduce spurious
details into the recovered image and act as semantic noise.
Consequently, the receiver should adaptively decide both whether to incorporate the text prior
and how much weight to assign to it at each masked position and each round.

In general, text information is introduced to improve masked-token prediction only when it
offers more reliable guidance than the visual context.
Specifically, the text prior should be incorporated when it is more reliable than
the visual prediction, whereas it should be omitted when its reliability falls below
that of visual inference.
Ideally, this corresponds to fusing the text prior at a masked position
$\ell \in \mathcal{M}^{(r)}$ whenever it assigns a higher probability
to the transmitted index $z_\ell$ than the visual prediction, i.e.,
$P_{\mathrm{t},\ell}(z_\ell) > P_{\mathrm{v},\ell}^{(r)}(z_\ell)$.

Because $z_\ell$ is unavailable at the receiver, we propose peak-ratio gated fusion (PRGF),
which uses each distribution's peak probability as an observable confidence proxy.
For each masked position $\ell \in \mathcal{M}^{(r)}$ with a valid text summary, we define
the peak ratio $R_\ell^{(r)}$ as
\begin{equation}
  \label{scdi-peak-ratio}
  R_\ell^{(r)} =
    \frac
      {\max_{k \in \mathcal{V}} P_{\mathrm{t},\ell}(k)}
      {\max_{k \in \mathcal{V}} P_{\mathrm{v},\ell}^{(r)}(k)}.
\end{equation}
Operating strictly on the masked set $\mathcal{M}^{(r)}$ determined by the reliability threshold
$\tau_\delta^{(r)}$ in \eqref{th}, PRGF takes the visual prediction as its default and activates
the text prior only when its peak confidence strictly exceeds that of the visual prediction,
i.e., $R_\ell^{(r)} > 1$.
Ties leave the gate closed, and if the text summary is unavailable or invalid, the receiver
bypasses PRGF and retains $P_{\mathrm{v},\ell}^{(r)}$ directly.

When the gate opens, we require the text weight $\alpha_\ell^{(r)}$ and visual weight
$1-\alpha_\ell^{(r)}$ to sum to one while reflecting the sharpened confidence ratio
$\alpha_\ell^{(r)}/(1-\alpha_\ell^{(r)}) = \bigl(R_\ell^{(r)}\bigr)^\zeta$, where $\zeta \ge 1$
is a sharpening exponent.
Solving for $\alpha_\ell^{(r)}$ yields
\begin{equation}
  \label{eq:scdi-text-gate}
  \alpha_\ell^{(r)} =
  \begin{cases}
    \dfrac{\bigl(R_\ell^{(r)}\bigr)^\zeta}{1 + \bigl(R_\ell^{(r)}\bigr)^\zeta},
      & R_\ell^{(r)} > 1, \\[8pt]
    0,
      & R_\ell^{(r)} \le 1.
  \end{cases}
\end{equation}
When $\zeta = 1$, the active weight reduces to direct peak-probability normalization, whereas
$\zeta > 1$ sharpens the weighting curve so that a more confident text prior rapidly dominates
the fusion while still preserving a strict rejection boundary at $R_\ell^{(r)} = 1$.
Across subsequent rounds, the receiver reuses the precomputed text peak and recomputes
only the visual peak from the updated context; as visual confidence improves,
$\alpha_\ell^{(r)}$ decreases monotonically and the gate closes automatically once the visual
peak reaches the text peak.
For $k \in \mathcal{V}$, the fused semantic distribution is then obtained as
\begin{equation}
  \label{psem1}
  P_{\mathrm{sem},\ell}^{(r)}(k) =
    \bigl(1 - \alpha_\ell^{(r)}\bigr) P_{\mathrm{v},\ell}^{(r)}(k)
    + \alpha_\ell^{(r)} P_{\mathrm{t},\ell}(k).
\end{equation}

In round $r$, \eqref{psem1} gives the semantic prediction distribution
$P_{\mathrm{sem},\ell}^{(r)}(k)$ at each masked position $\ell\in\mathcal M^{(r)}$.
Stacking these distributions in token-position order yields $\mathbf P_{\mathrm{sem}}^{(r)}$.
As shown in Fig. \ref{method}, the receiver converts these distributions into bit-level soft
information for the next LDPC decoding round.
For each target bit, the binary mapping $\beta$ in \eqref{bl} partitions the candidate indices
into two groups according to the bit value.
We first illustrate this grouping using the semantic probabilities alone.

Consider a two-bit token whose four possible labels $00,01,10,11$ have predicted probabilities
$p_{00},p_{01},p_{10},p_{11}$, respectively.
The probabilities that the first bit is 0 or 1 are $p_{00}+p_{01}$ and
$p_{10}+p_{11}$, respectively.
For the second bit, the corresponding probabilities are $p_{00}+p_{10}$ and $p_{01}+p_{11}$.
In our system, the visual codebook contains $K=1024$ entries, so each token
is represented by $B=10$ bits.
At any bit position $m$, 512 candidate indices have a label bit of 0 and the other
512 have a label bit of 1.
During iterative decoding, the receiver weights each candidate’s semantic probability using
decoder soft information from the other nine bits of the same token.
Following the sign convention in \eqref{cllr}, it computes the raw semantic LLR
$\lambda_{\mathrm{sem},\ell,m}^{\prime(r)}$ as the natural logarithm of the ratio of the total
weight of the bit-0 group to that of the bit-1 group.

The receiver collects the raw semantic LLRs for all masked positions in the bit order defined
in \eqref{bv} to form $\boldsymbol{\lambda}_{\mathrm{sem}}^{\prime(r)}$.
When one candidate group carries much more weight than the other, an incorrect prediction can
yield an LLR of large magnitude.
To limit its influence on subsequent decoding, we apply elementwise clipping, inspired by
probability-ratio clipping in proximal policy optimization (PPO).
The clipped semantic LLR vector is
\begin{equation}
  \label{rsem}
  \boldsymbol{\lambda}_{\mathrm{sem}}^{(r)} = \operatorname{clip}\!\left(
    \boldsymbol{\lambda}_{\mathrm{sem}}^{\prime(r)},-\kappa,+\kappa
  \right),
\end{equation}
where $\kappa>0$ is the per-bit clipping threshold.

\subsection{Iterative Feedback Between Semantic Inference and Channel Decoding}

The proposed receiver uses bidirectional feedback between semantic inference and LDPC decoding
to improve the reliability of image token recovery.
To retain information from semantic predictions across rounds, the receiver maintains a prior
$A_{\ell,m}^{(r)}$ for each image information bit $b_{\ell,m}$.
This prior is the semantic LLR supplied to the LDPC decoder for that bit in round $r$.
Initially, the receiver sets $A_{\ell,m}^{(0)}=0$ and performs the first decoding pass using
only the channel LLRs $\boldsymbol{\lambda}_{\mathrm{ch}}$.
Using the resulting bitwise posterior LLRs $\boldsymbol{\lambda}_{\mathrm{dec}}^{(0)}$,
it applies the criteria in Fig. \ref{t} to identify reliable tokens and form the initial set
of masked positions $\mathcal M^{(0)}$.
In each round, the retained tokens provide the visual context for predicting the masked tokens.
For each masked position $\ell\in\mathcal M^{(r)}$, the receiver scales the clipped semantic LLR
from \eqref{rsem} for each bit $m$ and combines it with the stored prior $A_{\ell,m}^{(r)}$.
This damped update yields the prior $A_{\ell,m}^{(r+1)}$ for the next decoding round as follows.
\begin{equation}
  \label{update}
  A_{\ell,m}^{(r+1)} =
  \begin{cases}
    (1-\eta)A_{\ell,m}^{(r)}
      + \eta\omega_{\mathrm{fb}}\lambda_{\mathrm{sem},\ell,m}^{(r)},
      & \ell\in\mathcal M^{(r)},\\[3pt]
    A_{\ell,m}^{(r)},
      & \ell\notin\mathcal M^{(r)},
  \end{cases}
\end{equation}
where $\omega_{\mathrm{fb}}$ scales the clipped semantic LLRs from the current round,
and the damping factor $\eta$ controls the relative contributions of the stored prior and the
scaled feedback to the update.
Following the image source bit order in \eqref{bv}, the receiver maps each updated
semantic prior $A_{\ell,m}^{(r+1)}$ to the systematic position corresponding to bit
$b_{\ell,m}$ in the LDPC codeword.
It sets the prior entries for parity and padding bits to zero, yielding the codeword-level prior
vector $\mathbf A_{\mathrm{full}}^{(r+1)}$.
Adding this vector elementwise to the original channel LLR vector
$\boldsymbol{\lambda}_{\mathrm{ch}}$ gives the decoder input for round $r+1$,
\begin{equation}
  \label{in}
  \boldsymbol{\lambda}_{\mathrm{in}}^{(r+1)} =
    \boldsymbol{\lambda}_{\mathrm{ch}} + \mathbf A_{\mathrm{full}}^{(r+1)}.
\end{equation}

Each interaction round uses the same set of original channel LLRs as its baseline.
The receiver reinitializes the BP messages using the decoder input LLRs in \eqref{in}
and applies the parity-check constraints to update the posterior LLRs of the information bits,
yielding $\boldsymbol{\lambda}_{\mathrm{dec}}^{(r+1)}$.
If further interaction rounds remain, the receiver reselects reliable tokens based on
the current decoding results, updates the visual context, and generates new semantic feedback
for the masked positions in $\mathcal M^{(r+1)}$.

After the prescribed final decoding round $r_{\mathrm{th}}$, the receiver performs a final token
screening pass on $\boldsymbol{\lambda}_{\mathrm{dec}}^{(r_{\mathrm{th}})}$ to retain reliable
tokens via hard bit decisions and $\beta^{-1}$.
For any remaining masked positions in $\mathcal{M}^{(r_{\mathrm{th}})}$, it executes
one final vision-text completion pass and selects the most probable codebook index
from $P_{\mathrm{sem},\ell}^{(r_{\mathrm{th}})}(k)$ to form the recovered image token
sequence $\hat{\mathbf{z}}$.
Algorithm~\ref{alg:scdi} summarizes the proposed SCDI procedure.

\begin{algorithm}[t]
  \caption{The proposed SCDI procedure}
  \label{alg:scdi}
  \begin{algorithmic}[1]
    \STATE \textbf{Input:} $\boldsymbol{\lambda}_{\mathrm{ch}}, T, \beta, \delta,
      \zeta, \kappa, \eta, \omega_{\mathrm{fb}}, r_{\mathrm{th}}$.
    \STATE \textbf{Output:} Recovered image tokens $\widehat{\mathbf z}$.
    \STATE \textbf{Initialization:} $A_{\ell,m}^{(0)} \gets 0$,
      $\boldsymbol{\lambda}_{\mathrm{dec}}^{(0)}
      \gets \operatorname{BP}(\boldsymbol{\lambda}_{\mathrm{ch}})$.
    \STATE Precompute $P_{\mathrm{t},\ell}$ by \eqref{pt} if the text parameters are valid.
    \FOR{$r \gets 0$ \textbf{to} $r_{\mathrm{th}}-1$}
      \STATE \textbf{Stage 1: Adaptive Token Screening}
      \STATE Compute token scores $\rho_\ell^{(r)}$ by \eqref{zllr}--\eqref{re}.
      \STATE Select $\mathcal S_\delta^{(r)}$ by BP stability, parity checks,
        and risk budget $\delta$.
      \STATE Form $\widetilde{\mathbf z}^{(r)}$ and $\mathcal M^{(r)}$.
      \STATE \textbf{Stage 2: Masked Token Completion}
      \STATE Predict $P_{\mathrm{v},\ell}^{(r)}$ with MaskGIT for $\ell\in\mathcal M^{(r)}$
        by \eqref{pv}.
      \STATE Obtain $P_{\mathrm{sem},\ell}^{(r)}$ by gated fusion
        \eqref{scdi-peak-ratio}–\eqref{psem1}.
      \STATE Derive $\boldsymbol{\lambda}_{\mathrm{sem}}^{\prime(r)}$ using the
        other $B-1$ bit posteriors.
      \STATE \textbf{Stage 3: Damped Feedback and LDPC Decoding}
      \STATE Clip semantic LLRs by \eqref{rsem} and update $A_{\ell,m}^{(r+1)}$
        by \eqref{update}.
      \STATE Form $\mathbf A_{\mathrm{full}}^{(r+1)}$ with zero parity and padding entries.
      \STATE Restart BP with $\boldsymbol{\lambda}_{\mathrm{in}}^{(r+1)}$ from \eqref{in}
        to obtain $\boldsymbol{\lambda}_{\mathrm{dec}}^{(r+1)}$.
    \ENDFOR
    \STATE Screen $\boldsymbol{\lambda}_{\mathrm{dec}}^{(r_{\mathrm{th}})}$ to form
      $\widetilde{\mathbf{z}}^{(r_{\mathrm{th}})}$ and $\mathcal{M}^{(r_{\mathrm{th}})}$.
    \STATE Complete $\mathcal{M}^{(r_{\mathrm{th}})}$ to form $\widehat{\mathbf{z}}$.
    \RETURN $\widehat{\mathbf{z}}$.
  \end{algorithmic}
\end{algorithm}

\section{Experimental Results and Analysis}

In this section, we evaluate the proposed SCDI scheme against existing token communication
receivers in terms of image token recovery accuracy, time–frequency image reconstruction
quality, and downstream interference recognition performance.
We first introduce the main parameter settings for the experiments.

\subsubsection{Dataset Preparation}
We used MATLAB to generate a simulated dataset covering eight interference types
described in \cite{4_1}: single-tone, multitone, noise frequency modulation,
linear frequency sweep, partial-band, sinusoidal frequency modulation, comb-spectrum,
and four-ary frequency-shift keying.
Given our focus on token transmission performance, we excluded extremely low
interference-to-noise ratios (INRs) from the evaluation.
For each interference type, we generated 100 signal samples at each of six INR levels ranging
from 0 to 10 dB in 2 dB increments.
To capture the temporal variation in spectral content, we applied the STFT to each sample and
converted the resulting time–frequency representation into a grayscale image with a resolution
of $256 \times 256$ pixels.
The test dataset contains 4,800 images, with 600 images per interference type.

\subsubsection{Model Selection}
At the transmitter, we use VQGAN \cite{4_2} with a batch size of 32, feeding 32 grayscale
time-frequency images into the visual encoder at a time to convert them into discrete tokens.
Specifically, the VQGAN encoder maps each $256 \times 256$-pixel image to a $16 \times 16$
feature grid, and the vector quantizer assigns each feature vector to its nearest entry in a
$K = 1024$ codebook, yielding $L = 256$ tokens with $B = 10$ bits per token.
In the text branch, the transmitter extracts a compact time--frequency summary
from the spectrogram--specifically, the quantized mean intensity and standard deviation
over an $8 \times 8$ grid, together with the dominant ridge location and intensity
across $16$ time segments.
Qwen2.5-0.5B-Instruct \cite{4_3} generates a concise qualitative description from these
measurements, while the structured summary is appended in a fixed format to preserve numerical
precision across all eight interference types.

At the receiver, we use MaskGIT pretrained on $256 \times 256$ images
for masked token prediction.
To estimate the text-derived prior, the receiver combines each masked token's positional
encoding with local grid-statistic and ridge descriptors extracted from the recovered summary
to form a $62$-dimensional aligned feature vector.
A single three-layer fully connected MLP, shared across all $256$ token positions,
maps this vector to the position-specific prior over the $1024$ codebook entries.
It uses two hidden layers of $192$ units with SiLU activations, followed by a temperature-scaled
softmax output layer with temperature $1.1$.
Using separately generated samples strictly disjoint from the 4,800-image test set, the MLP
is trained on 3,840 images via AdamW with the cross-entropy loss, while 480 additional images
are used for validation and model selection.
After the final round, the VQGAN decoder reconstructs the time--frequency image
from the recovered tokens.
For downstream interference recognition, we adopt a modified ResNet based on \cite{4_4} as
the classification model, and to ensure a fair comparison, we evaluate all receiver schemes
with the same trained classifier.

\subsubsection{Communication Parameter Settings}
The image branch uses the rate-$1/2$ systematic QC-LDPC code specified in IEEE 802.11n,
with a block length of $1944$ bits, followed by Gray-mapped 16-QAM modulation.
The text branch uses BPSK to improve the reliability of auxiliary text transmission.
Assuming perfect synchronization with full channel state information (CSI) at the receiver,
we evaluate the system over AWGN, Rician fading ($K_{\mathrm{R}} = 3\text{ dB}$),
and Rayleigh fading channels.
The receiver performs $30$ BP iterations per LDPC decoding pass.
For SCDI, we set the risk budget to $\delta = 0.01$, the MaskGIT softmax temperature to $1.5$,
and the PRGF sharpening exponent to $\zeta = 3$.
During semantic feedback, the per-bit semantic LLR clipping threshold is $\kappa = 4$,
the feedback weight is $\omega_{\mathrm{fb}} = 0.6$, and the damping factor is $\eta = 0.5$.
The maximum number of SCDI rounds is $r_{\mathrm{th}} = 10$.

\begin{figure*}[t]
  \centering
  \includegraphics[width=7.2in]{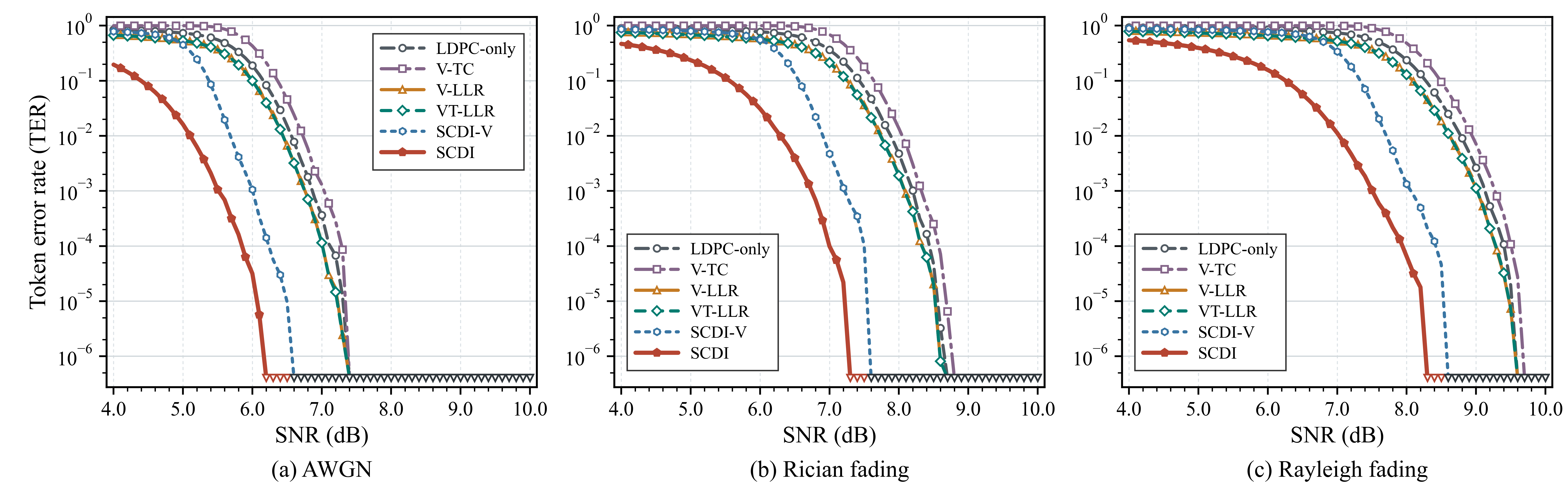}
  \caption{TER comparison of different methods versus SNR under different channel models:
    (a) AWGN channel, (b) Rician fading channel, and (c) Rayleigh fading channel.
    Downward triangles $\scriptstyle\bigtriangledown$ indicate zero observed token errors
    at the corresponding SNR.}
  \label{ter}
\end{figure*}

\subsubsection{Evaluation Metrics}
We first assess image token recovery using the token error rate (TER), defined as
the fraction of transmitted image tokens whose recovered codebook index differs from the
transmitted index \cite{1_16}.
We then evaluate the quality of the reconstructed images using peak signal-to-noise
ratio (PSNR), learned perceptual image patch similarity (LPIPS), and the structural
similarity index (SSIM).
These metrics quantify pixel-level fidelity, perceptual differences, and structural
similarity, respectively.
Finally, we evaluate downstream performance using interference recognition accuracy, defined as
the fraction of samples correctly classified from their reconstructed images.

\subsubsection{Baselines}
We compare the proposed SCDI method with the following receiver schemes.

\begin{itemize}
  \item \textbf{Conventional LDPC receiver (LDPC-only).}
    After soft demodulation and LDPC decoding, the receiver maps hard decisions on the
    information bits back to image token indices.

  \item \textbf{One-way visual token completion (V-TC).}
    The receiver masks unreliable tokens after LDPC decoding.
    MaskGIT then uses the retained tokens as context to predict the final codebook
    index at each masked position.

  \item \textbf{One-way LLR fusion with visual context (V-LLR).}
    The receiver converts each masked position's visual prediction into bitwise semantic LLRs
    and makes final decisions from a fixed-weight sum of these LLRs and the corresponding
    decoder posterior LLRs \cite{1_26}.

  \item \textbf{One-way LLR fusion with visual context and text (VT-LLR).}
    Drawing on text-assisted image recovery in~\cite{1_22}, this scheme fuses the visual
    prediction with a text-derived prior at each masked position.
    It then combines the resulting semantic LLRs with the decoder posterior LLRs as in V-LLR.

  \item \textbf{Vision-only SCDI (SCDI-V).}
    This variant predicts masked tokens from visual context alone.
    In each round, the receiver adds the updated semantic priors to the original
    channel LLRs, reruns LDPC decoding, and uses the new posteriors to update the masked
    positions and visual context.
\end{itemize}

\subsection{Recovery Performance Comparison and Analysis}

We first evaluate the TER performance of the six receiver schemes across received SNRs over
AWGN, Rician fading, and Rayleigh fading channels, as shown in Fig.~\ref{ter}, which reflects
their underlying token recovery capability.
Although harsher fading conditions shift the SNR required for reliable recovery upward, the
relative performance trends among the six schemes remain consistent across all three channels,
with the proposed SCDI achieving the lowest TER over the entire SNR range.
Taking the AWGN channel in Fig.~\ref{ter}(a) as a reference, LDPC-only exhibits a high error
rate in the low-to-moderate SNR regime and does not reach zero observed errors until $7.4$~dB.
V-TC performs even worse than LDPC-only, as too few reliable tokens survive screening at
low-to-moderate SNRs to provide sufficient visual context, while direct replacement discards
residual soft information from the channel decoder.
By fusing visual semantic LLRs with LDPC posterior LLRs, V-LLR consistently outperforms
LDPC-only across all SNRs, and incorporating the text prior in VT-LLR yields
a slight further improvement.
Nevertheless, all of these one-way schemes still require $7.4$~dB to achieve zero errors:
making final decisions after a single completion or fusion pass leaves no parity-check feedback
to verify LAM predictions, so hallucination-induced errors can be avoided only when the initial
decoding output is already reliable on its own.

To overcome this limitation, SCDI-V introduces bidirectional iterative interaction between
semantic inference and channel decoding, allowing parity-check constraints to verify and refine
semantic predictions across rounds.
Under AWGN, SCDI-V reaches zero observed errors at $6.6$~dB, $0.8$~dB earlier than LDPC-only.
By further integrating the text prior, SCDI delivers additional gains at both low SNRs
and the error-free boundary, reducing the $4.0$~dB TER from $8.41 \times 10^{-1}$ for LDPC-only
to $1.96 \times 10^{-1}$ and achieving zero observed errors at $6.2$~dB ($1.2$~dB gain).
Crucially, because SCDI fundamentally enhances the reliability of demodulated bit-level
soft information regardless of specific channel statistics, these advantages carry over
consistently to fading channels.
Under Rician fading in Fig.~\ref{ter}(b), SCDI reaches zero errors at $7.3$~dB, yielding
a $1.4$~dB gain over LDPC-only ($8.7$~dB).
Under Rayleigh fading in Fig.~\ref{ter}(c), it converges to zero errors at $8.3$~dB ($1.3$~dB
gain over LDPC-only at $9.6$~dB).
Overall, these results yield three main takeaways: 1) LAM predictions should be fused with
channel decoding in soft-information form to ensure consistent gains; 2) bidirectional
semantic--decoding interaction is the primary driver of performance improvement, effectively
curbing model hallucinations; and 3) cross-modal text priors provide semantic guidance at low
SNRs, further extending the reliable communication boundary.
Given the consistent performance trends across all three channels, the subsequent experiments
are conducted over the AWGN channel for conciseness.

\begin{figure*}[t]
  \centering
  \includegraphics[width=7.2in]{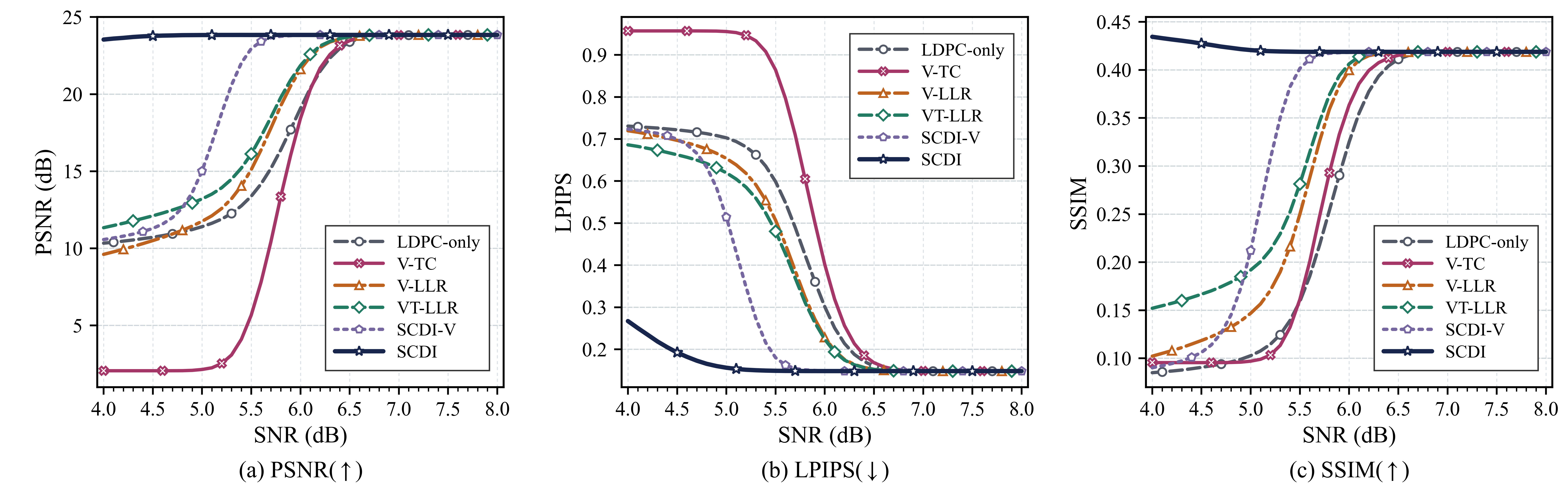}
  \caption{Image reconstruction quality comparison of different methods versus SNR: (a) PSNR
    ($\uparrow$), (b) LPIPS ($\downarrow$), and (c) SSIM ($\uparrow$).}
  \label{pic}
\end{figure*}

\begin{figure}[t]
  \centering
  \includegraphics[width=3.5in]{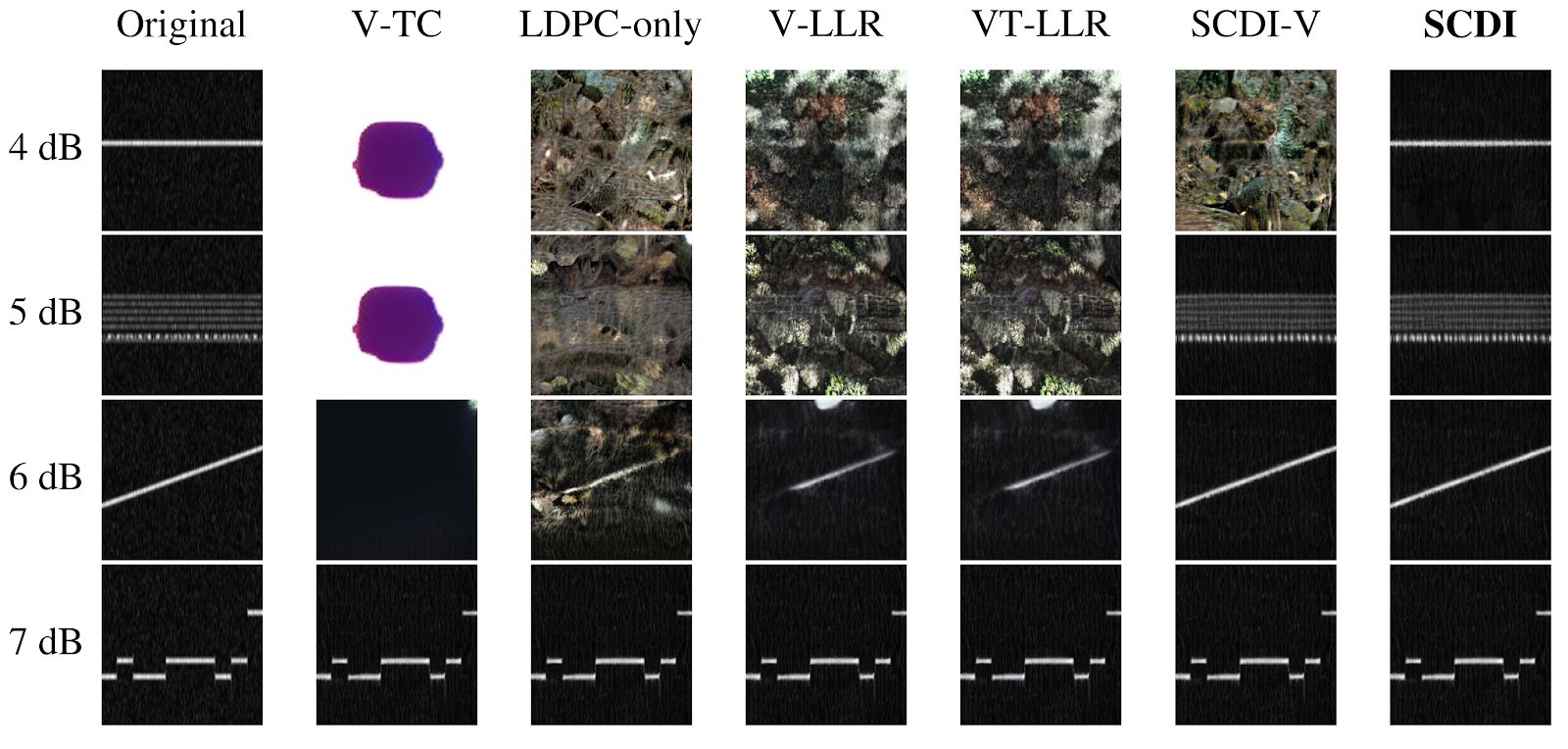}
  \caption{Visual comparison of reconstructed interference time--frequency
    images at different SNRs.}
  \label{vis}
\end{figure}

Once the image tokens are recovered, the receiver reconstructs the time--frequency image
through the visual decoder.
Fig. \ref{pic} compares the reconstruction quality of the different schemes across SNRs
in terms of PSNR, LPIPS, and SSIM.
As the SNR increases and token recovery becomes error-free, all schemes converge to the same
performance plateau (approximately $23.84$~dB in PSNR, $0.15$ in LPIPS, and $0.42$ in SSIM).
Because discrete quantization and decoding in VQGAN impose an inherent lossy reconstruction
bound, even exact token recovery cannot reproduce the original image identically.
Across the entire SNR range, the proposed SCDI achieves the best reconstruction quality on all
three metrics, with particularly pronounced gains at low SNRs.
Even when the TER remains high in this regime, the text-derived prior leverages interference
features to constrain erroneous tokens to visually similar neighboring codebook entries,
preserving the macroscopic structure and intensity distribution of the time--frequency
image despite index mismatches.
LPIPS is most sensitive to local high-frequency details and reflects this mechanism:
at $4.0$~dB, SCDI already lowers LPIPS to roughly $0.27$, yet full convergence to $0.15$ is not
reached until $5.0$--$5.5$~dB.
In addition, the SSIM of SCDI at very low SNRs is slightly higher than its high-SNR value.
Since the spectrogram background contains random noise textures, the smoother background
reconstruction guided by semantic priors at low SNRs slightly favors local mean and variance
statistics; nevertheless, both PSNR and LPIPS, which better capture pixel-level and perceptual
fidelity, improve monotonically with SNR.

Fig. \ref{vis} further illustrates visual reconstruction examples of randomly selected
interference samples at different SNRs.
As observed, the proposed SCDI clearly restores the time--frequency patterns and primary
contours of the interference at noticeably lower SNRs.
Overall, these results confirm that SCDI not only accelerates exact token convergence but
also maintains high-fidelity time--frequency reconstruction under harsh channel conditions,
providing reliable inputs for downstream interference recognition.

\begin{figure}[t]
  \centering
  \includegraphics[width=3.5in]{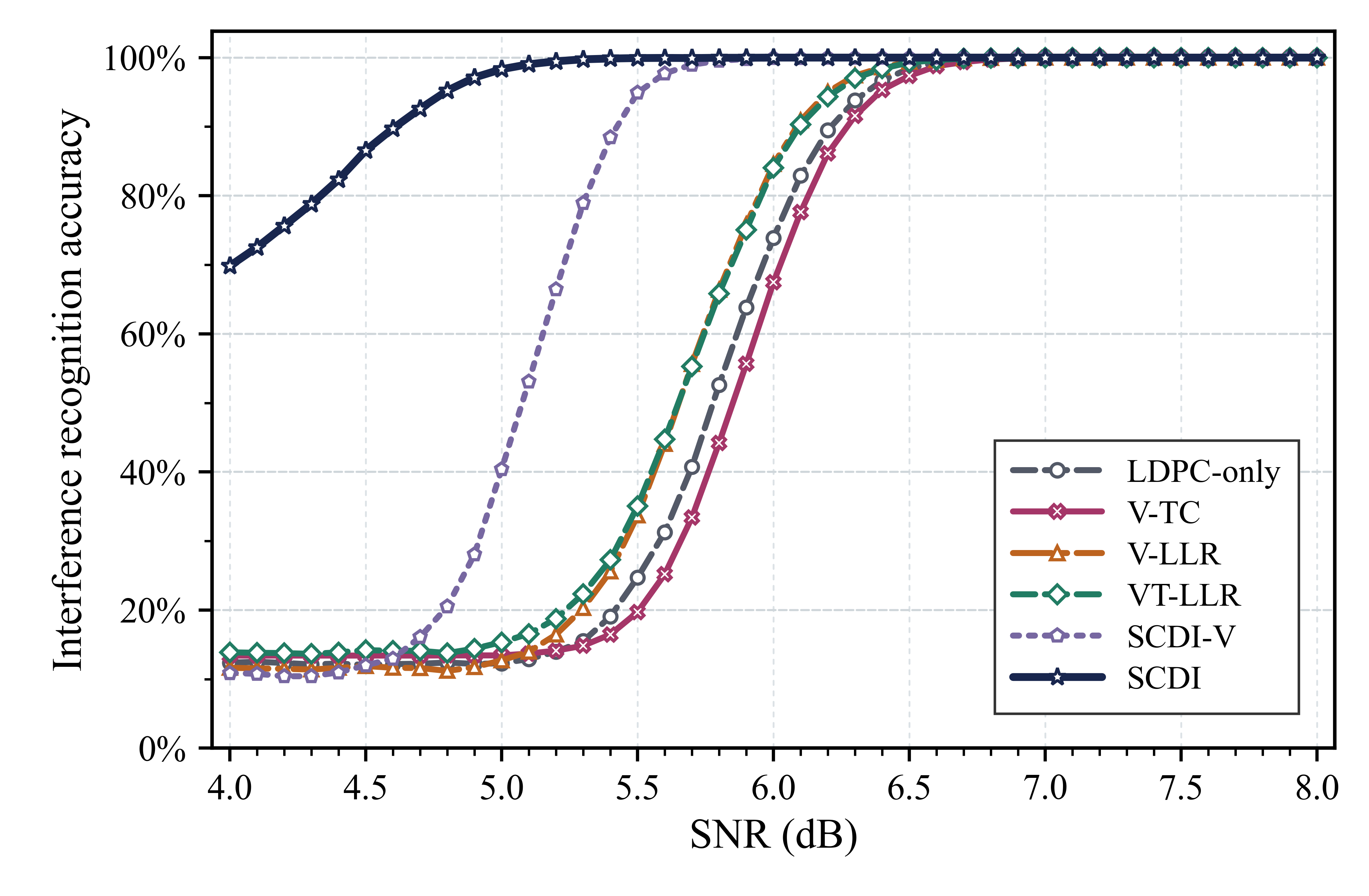}
  \caption{Interference recognition accuracy of different methods versus SNR.}
  \label{jam}
\end{figure}

Finally, we evaluate the downstream interference recognition performance of the different
schemes, as shown in Fig.~\ref{jam}.
Even at a low SNR of $4.0$~dB, the proposed SCDI achieves a recognition accuracy of $69.83\%$
owing to its high-fidelity time--frequency structural reconstruction.
To reach $90\%$ and $99\%$ accuracy, SCDI requires only $4.7$~dB and $5.1$~dB,
respectively, yielding SNR gains of $0.7$--$0.8$~dB over SCDI-V and $1.5$--$1.6$~dB
over conventional LDPC-only.
These results demonstrate that the proposed token communication scheme reliably supports
downstream tasks even under harsh channel conditions.

\subsection{Ablation Studies}

\begin{figure}[t]
  \centering
  \includegraphics[width=3.5in]{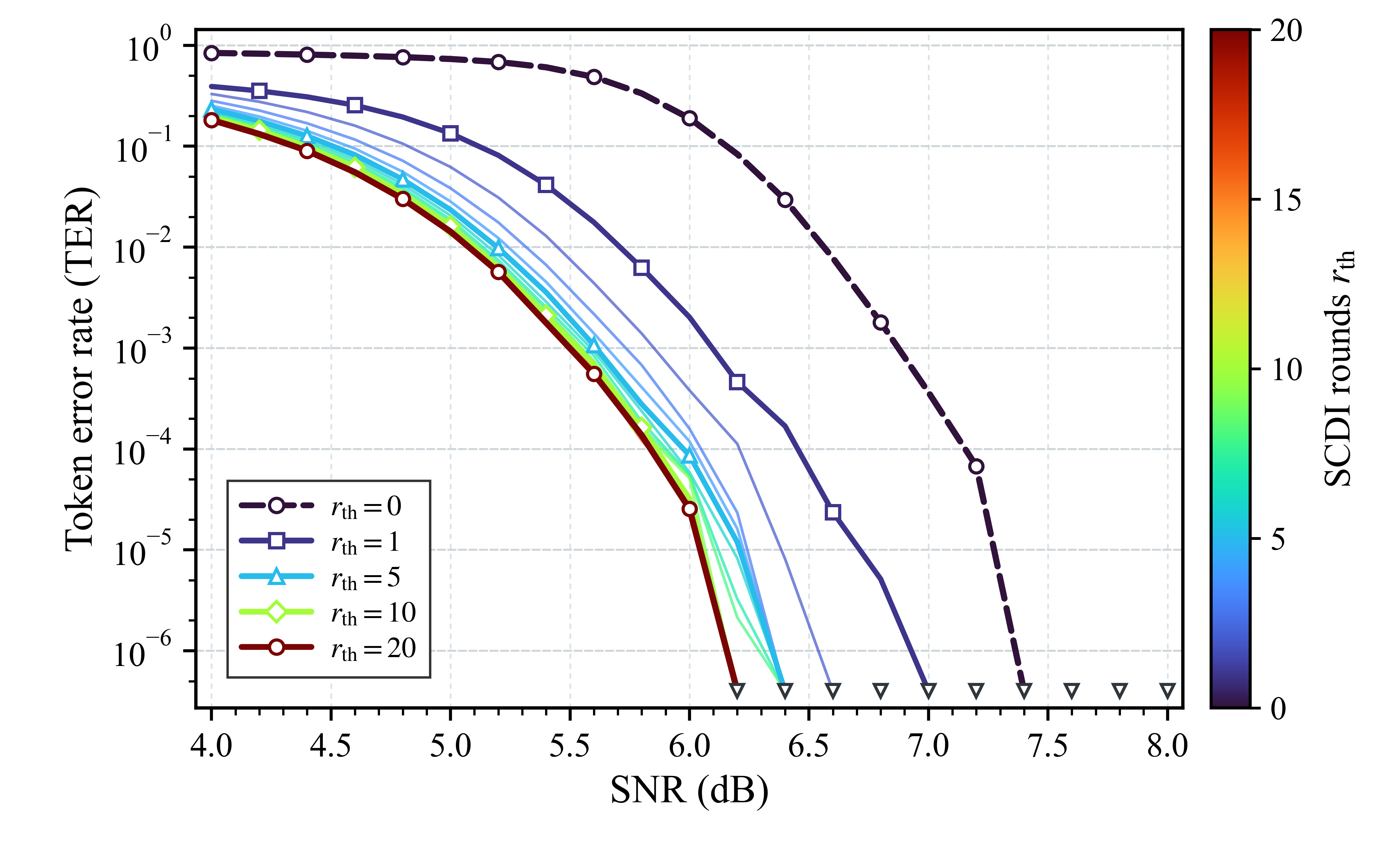}
  \caption{TER performance of SCDI versus SNR under different numbers of interaction rounds
    $r_{\mathrm{th}}$ ($r_{\mathrm{th}} = 0$ corresponds to LDPC-only).}
  \label{r}
\end{figure}

Since bidirectional semantic--decoding iterative interaction is the core contribution of this
work, we further examine its impact on receiver performance in terms of TER.
First, Fig. \ref{r} evaluates the effect of the maximum number of interaction rounds
$r_{\mathrm{th}}$ on the recovery performance of SCDI.
As $r_{\mathrm{th}}$ increases, the ongoing interaction between semantic inference and channel
decoding substantially lowers the TER across all SNRs.
Beyond $10$ rounds, however, additional iterations yield only marginal gains.
Balancing recovery performance against computational complexity, we adopt $r_{\mathrm{th}} = 10$
as the default setting.

\begin{figure}[t]
  \centering
  \includegraphics[width=3.2in]{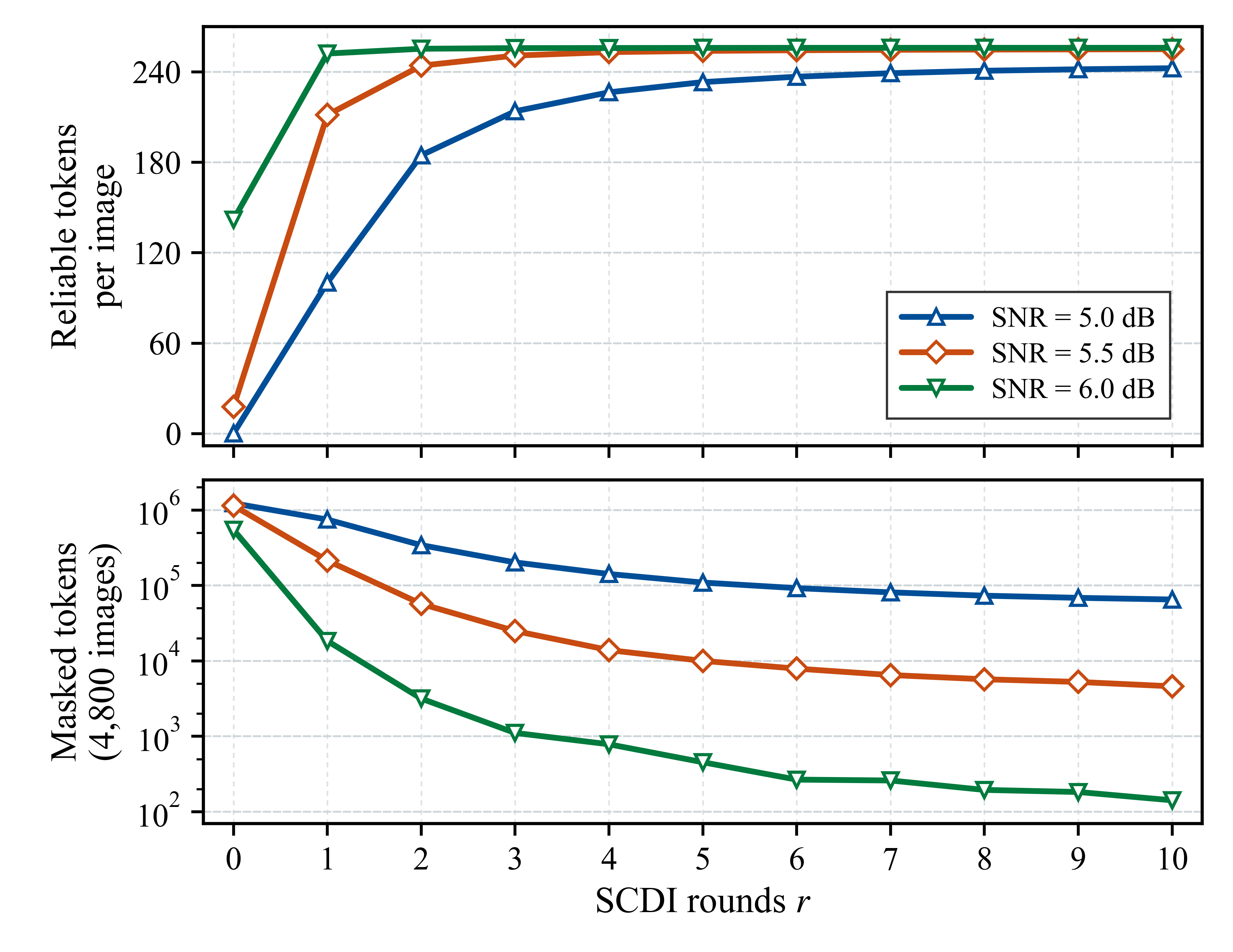}
  \caption{Evolution of reliable and masked token counts across SCDI rounds $r$ at different
    SNRs ($r = 0$ corresponds to LDPC-only).}
  \label{see}
\end{figure}

To further examine the mechanism behind these iterative gains, Fig. \ref{see} tracks the average
number of reliable tokens per image and the total number of masked tokens across all $4{,}800$
images over rounds $0$--$10$.
Because the adaptive screening module enforces a strict risk budget to prevent erroneous
tokens from corrupting the context, only a fraction of tokens pass screening after
initial LDPC decoding ($r = 0$).
As iterations proceed, semantic soft information is fed back to the masked positions to assist
channel decoding, allowing an increasing number of initially unreliable tokens to satisfy
the strict reliability criterion.
By round $10$, the average number of reliable tokens per image rises to $242.43$, $255.04$,
and $255.97$ (out of $256$) at $5.0$, $5.5$, and $6.0$~dB, respectively, while the total number
of masked tokens drops by orders of magnitude (e.g., from $547{,}394$ to $142$ at $6.0$ dB).
This progression directly confirms the necessity of the proposed bidirectional iterative
mechanism in progressively expanding reliable context for accurate token recovery.

\begin{figure}[t]
  \centering
  \includegraphics[width=3.2in]{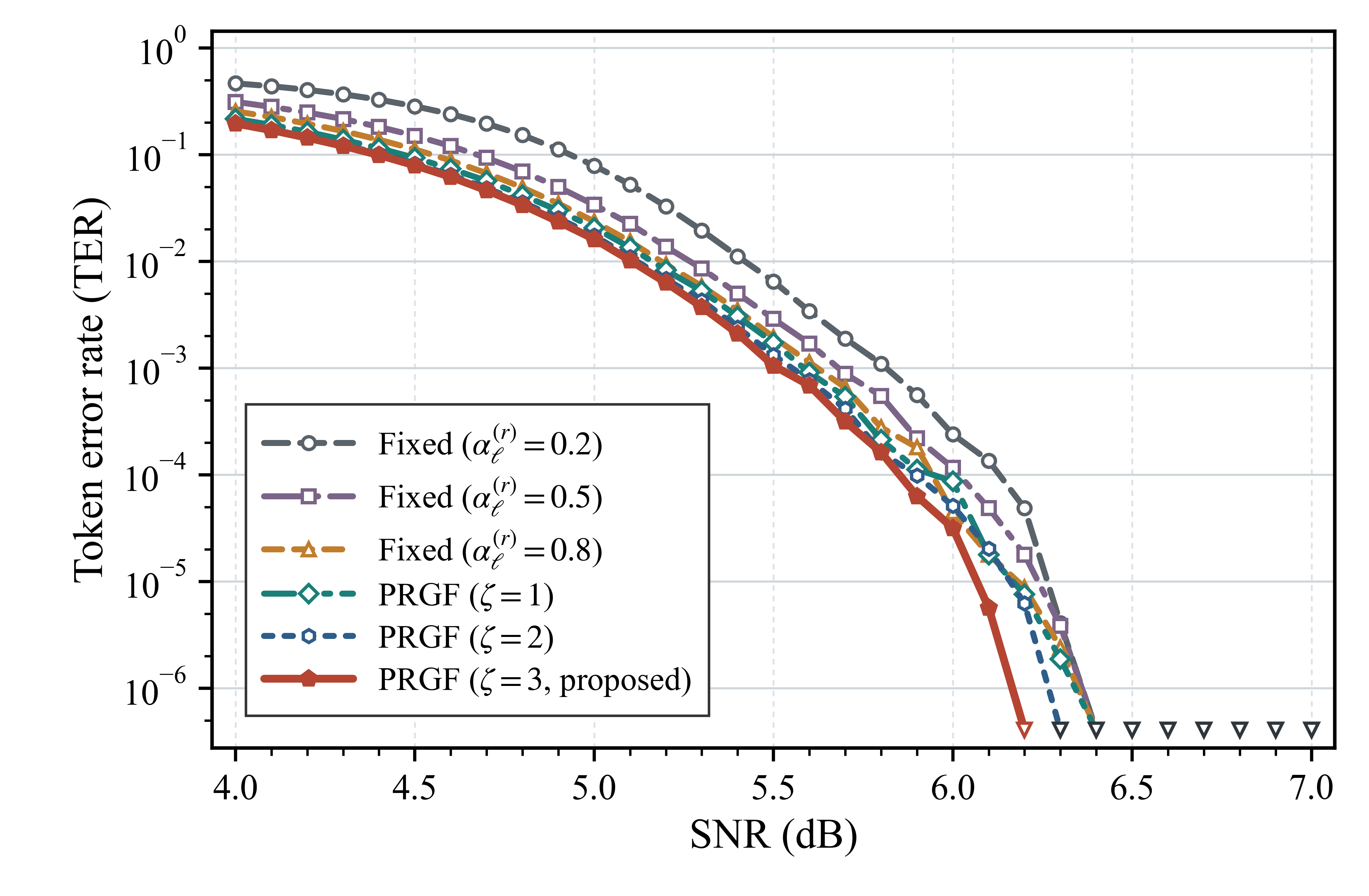}
  \caption{TER performance of SCDI versus SNR over the AWGN channel under fixed text-weight
    fusion and adaptive PRGF.}
  \label{wei}
\end{figure}

In addition, we evaluate the adaptive vision-text fusion mechanism by comparing
the TER performance of the proposed PRGF with fixed text-weight baselines
($\alpha_\ell^{(r)} \in \{0.2, 0.5, 0.8\}$) over the AWGN channel.
As shown in Fig.~\ref{wei}, PRGF generally outperforms fixed-weight fusion, validating the
effectiveness of selective text fusion and adaptive weight selection.
Meanwhile, increasing the fixed text weight from $0.2$ to $0.8$ yields a clear reduction in TER.
This is because, at low SNRs or in early decoding rounds when reliable visual context is scarce,
the text summary provides a macro-level time--frequency structural prior that offers
more robust initial guidance.
Through the bidirectional iterative refinement of SCDI, reliable visual context then accumulates
across rounds, enabling progressively more accurate visual recovery in subsequent rounds.
Within PRGF, a larger sharpening exponent $\zeta$ assigns a higher fusion weight to the text
prior whenever its confidence dominates.
Setting $\zeta = 3$ reinforces this early text guidance while allowing the gate to fall back
automatically to the visual prediction once the visual context becomes sufficiently reliable,
thereby avoiding redundant text noise and achieving the best reception performance.

\subsection{Communication Overhead Analysis}

To evaluate the transmission efficiency of the proposed SCDI scheme, we compare the pre-coding
payload (source bits) and post-LDPC transmitted bits across five transmission approaches:
the raw I/Q sequence, raw grayscale image pixels, lossless PNG images, image tokens only,
and the proposed SCDI (joint image-token and text transmission).
As listed in Table~\ref{tab:transmission_bits}, SCDI requires only $3{,}328$ source bits
and $7{,}776$ transmitted bits, substantially reducing communication overhead compared
with conventional methods.
Specifically, it reduces source and transmitted bits by $98.84\%$ and $98.65\%$ relative to
lossless PNG images, by $99.37\%$ and $99.26\%$ relative to raw image pixels, and by $99.75\%$
and $99.70\%$ relative to the raw I/Q sequence (with $64$ bits per I/Q component).

Compared with unimodal image tokens only transmission, incorporating the auxiliary text branch
in SCDI adds only $768$ source bits ($1{,}944$ transmitted bits after coding).
While keeping the overall overhead on the order of a few kilobits, this modest addition delivers
the substantial low-SNR gains and cross-modal semantic fidelity observed earlier.
Overall, these results show that the proposed scheme markedly reduces bit overhead while
maintaining reliable token recovery and downstream interference recognition, showing promising
potential for future bandwidth-constrained and massive wireless communication scenarios.

\begin{table}[t]
  \centering
  \caption{Communication overhead across different schemes}
  \label{tab:transmission_bits}
  \small
  \renewcommand{\arraystretch}{1.2}
  \begin{tabular*}{\columnwidth}{@{\extracolsep{\fill}}lcc@{}}
    \hline
    Method             & Source bits    & Transmitted bits \\
    \hline
    Raw I/Q sequence   & 1,310,720      & 2,622,456        \\
    Raw image pixels   & 524,288        & 1,049,760        \\
    Lossless PNG image & 286,541        & 574,036          \\
    Image tokens only  & 2,560          & 5,832            \\
    Proposed SCDI      & \textbf{3,328} & \textbf{7,776}   \\
    \hline
  \end{tabular*}
\end{table}

\section{Conclusion}

This paper proposed the SCDI receiver framework for interference recognition in
task-oriented token communications.
The receiver applies adaptive threshold screening to curb context contamination and employs
time-frequency aligned peak-ratio gated fusion to adaptively incorporate text priors based
on prediction confidence, offering reliable cross-modal guidance at low SNRs while avoiding
redundant text noise once visual context matures.
Through multi-round iterative interaction, it combines the error-correction capability
of channel decoding with the reasoning capability of LAMs to achieve reliable token recovery.
Experimental results demonstrate that, by refining and enhancing demodulated soft
information from the semantic dimension, the proposed framework maintains consistent recovery
advantages across AWGN, Rician, and Rayleigh fading channels while improving downstream
interference recognition.
Moreover, it reduces transmission overhead by roughly two orders of magnitude relative to raw
signals and lossless image formats, demonstrating joint gains in both reception reliability
and communication efficiency.

Future work will further investigate receiver performance under imperfect CSI.
In addition, domain-specific large models for wireless communications can be developed
and combined with signal reconstruction from reliably recovered tokens to support diverse
downstream tasks such as spectrum monitoring, signal recognition, and resource scheduling
in next-generation intelligent wireless networks.

\bibliographystyle{IEEEtran}
\bibliography{references}

\end{document}